\documentclass[12pt]{article}
\usepackage[margin=1in]{geometry}
\usepackage{amsmath,amssymb,bm}
\usepackage{textcomp}
\usepackage{float}
\usepackage[font=small]{caption}
\usepackage{graphicx}
\usepackage{booktabs}
\usepackage[sort&compress, numbers]{natbib}
\usepackage[colorlinks=true,linkcolor=blue,citecolor=blue,urlcolor=blue]{hyperref}
\hypersetup{pdftitle={Spatially multiplexed atom interferometry for mapping structured forces and fields},pdfauthor={Vigneshwaran Chandrasekaran et al.}}
\usepackage{authblk}
\usepackage{microtype}
\newcommand{\wrap}{\operatorname{wrap}}

\title{Spatially multiplexed atom interferometry for mapping structured forces and fields}
\author[1,*]{Vigneshwaran Chandrasekaran}
\author[1]{Annesh Mukhopadhyay}
\author[1]{Grant David Meadors}
\author[1]{Kevin C. Henderson}
\author[1,*]{Changhyun Ryu}
\affil[1]{Los Alamos National Laboratory, Los Alamos, NM, USA}
\affil[*]{Correspondence to: vcha@lanl.gov; cryu@lanl.gov}
\date{}

\begin{document}
\maketitle

\begin{abstract}
Atom interferometers can probe spatially varying forces by comparing measurements across an array while rejecting shared phase noise. However, compact force mapping requires dense sampling within a limited span and enough interrogation time for weak signals to accumulate. Here we demonstrate spatially multiplexed atom interferometry with rubidium-87 Bose--Einstein condensates interrogated by common light pulses. By varying coil currents, we probe a spatially varying magnetic force with three interferometers in a line. A joint fit recovers the phase slope from the outer sites and estimates curvature using the middle site. Next, we use five interferometers over the same 2 mm span and find that the two additional interior measurements improve the precision of the curvature fit. Furthermore, we use an optical waveguide to support the atoms against gravity, extending three-site interrogation from 20 to 150 ms without requiring a longer free-fall distance and preserving spatial phase readout. Together, denser sampling and longer interrogation offer a route to distinguishing weak, localized forces from spatially varying backgrounds within a compact sensor.

\end{abstract}

\section*{Introduction}
Atom interferometers measure inertial and external forces through the phase accumulated between matter-wave paths \cite{KasevichChu1991,Peters1999,Cronin2009,Bongs2019}. In a gradiometer, two atomic samples share their interrogation pulses so that a phase difference can be recovered even when vibration or laser phase noise obscures the phase of either sample \cite{Snadden1998,McGuirk2002,Foster2002,Callaghan2026}. This measurement gives the overall change across the baseline. A nearby mass or a magnetic source can produce a curved profile with the same endpoint difference as a smooth background, which makes the two responses indistinguishable to a two-site instrument \cite{Fixler2007,Rosi2014}. Spatial variations in the interrogation light can also imprint position-dependent phases \cite{Xu2024,Schkolnik2015,Junca2026}. Distinguishing force signals from optical phase shifts also matters for long-baseline atom interferometers designed to detect weak gravitational signals \cite{Graham2013,Canuel2018,Abe2021MAGIS}. Long-baseline atom interferometer arrays have also been proposed to mitigate gravity gradient noise in searches for low-frequency gravitational waves and ultralight dark matter \cite{Chaibi2016,Badurina2023}.

Rosi et al. used three vertically launched atomic clouds and correlated interferometer readout to measure the curvature of a gravitational field shaped by tungsten source masses \cite{Rosi2015}. This experiment established how a third sample can recover information beyond a single gradient. Stolzenberg et al. used simultaneous interferometers in reconfigurable two-dimensional Bose--Einstein condensate (BEC) arrays to resolve acceleration and rotation, and analysed the array’s sensitivity to gravitational gradients and higher spatial derivatives \cite{Stolzenberg2025}. Petrucciani et al. used tunnelling to operate parallel Mach--Zehnder interferometers in arrays of trapped BEC double wells and rejected shared trap fluctuations through differential readout \cite{Petrucciani2026}. Spatial information can also come from the image of an individual interferometer. Phase shear and point-source interferometry encode phase variation in fringes across an expanded cloud \cite{Sugarbaker2013,Dickerson2013}, and spatially resolved image analysis can recover complex phase patterns within an atomic sample \cite{Seckmeyer2025}. Entangled atomic sensor arrays offer a complementary route to improving the precision of multiple spatial observables \cite{Li2026}. A practical challenge for compact force sensing is to recover the spatial profile within a fixed span and retain that information as interrogation time increases.

Here we demonstrate spatially multiplexed atom interferometry (SMAI) with independently prepared, localized $^{87}$Rb BECs that share a standing-wave pulse sequence. Each BEC provides a separate interferometer output. We use the simultaneous outputs to reconstruct the spatial phase profile even when vibration and optical path fluctuations drive large changes in the phase shared by all sites. The localized samples let us compare the spatial information recovered with different numbers of readouts over the same span.

We use three sites to measure the phase slope and the departure of the central phase from the line through the endpoints. Varying a controlled magnetic source separates the field-dependent response from a background that remains fixed across settings. We then place two more BECs within the same 2.0~mm span and compare fits to the same shots to isolate the gain from the additional readouts. Optical waveguides have been used for linear atom interferometry \cite{McDonald2013}. We extend this capability to a three-site array and recover the spatial phase profile after 150~ms of guided interrogation. These results show that combining correlated spatial readout with optical waveguide confinement can let the array sample the interior of a fixed span while allowing weak forces more time to accumulate phase.

\begin{figure}[tbp]
    \centering
    \includegraphics[width=0.98\linewidth]{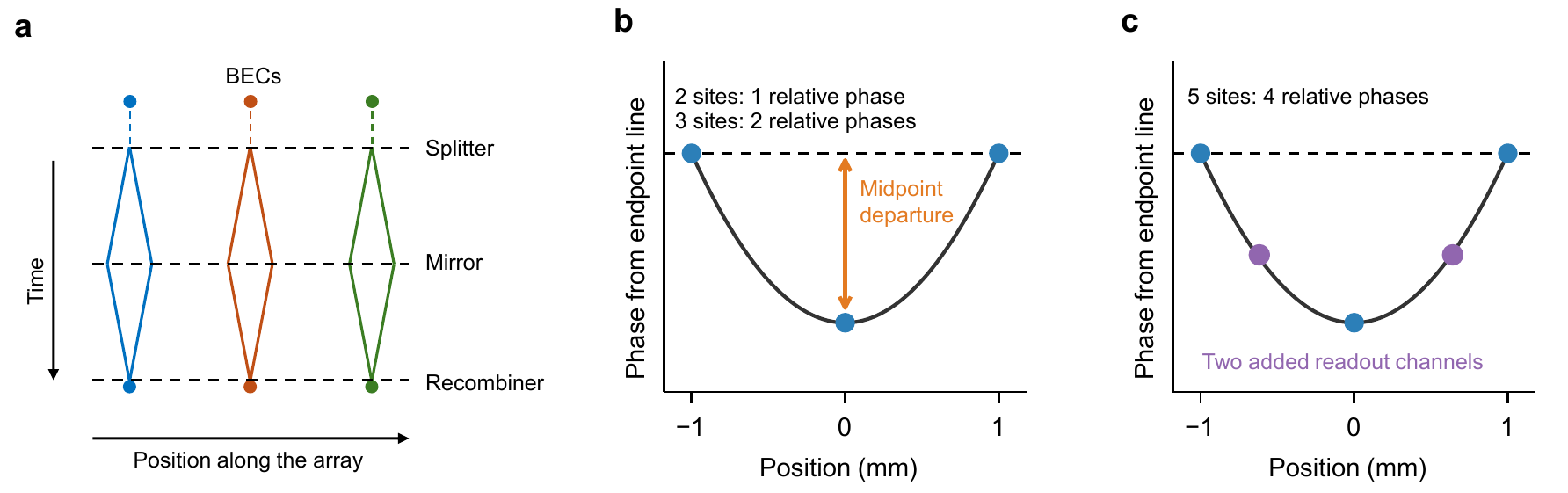}
    \caption{\textbf{Sampling a spatial phase profile with simultaneous atom interferometers.}
    \textbf{a,} The schematic shows axial position horizontally and time downward. Dashed horizontal lines mark the shared pulse times, and solid lines trace the matter-wave arms. A mirror pulse reverses the relative arm motion at $T$ and the arms meet at $2T$.
    \textbf{b,} Three sites sample a profile whose midpoint departs from the line through the two outer phases.
    \textbf{c,} Two additional sites sample the same profile. A comparison on the same shots shows how the extra channels affect precision for a fixed spatial contrast. A covariance-weighted fit can also use those locations to estimate the smooth profile. Two, three and five sites provide one, two and four independent relative phases, respectively. The last two panels are schematic.}
    \label{fig:fig1}
\end{figure}

\section*{Results}

\subsection*{Spatially multiplexed atom interferometry}

We prepare arrays of $^{87}$Rb BECs in individual optical traps along the measurement axis. The number of tones in the acousto-optic modulator waveform sets the number of traps, and their frequencies control the trap positions and separations. We release the atoms before the first pulse in the free-fall measurements. In the guided configuration, a common optical waveguide provides transverse confinement for all sites during interrogation. We interrogate all sites simultaneously with the same symmetric three-pulse standing-wave interferometer sequence \cite{Wang2005}. The first pulse separates each BEC into momentum states differing by $4\hbar k$ \cite{Wu2005}. A mirror pulse reverses their relative motion after an interrogation time $T$, and a final pulse recombines the wave packets at $2T$. After time of flight, the $-2\hbar k$, $0$ and $+2\hbar k$ output populations are resolved independently at each site (Fig.~\ref{fig:fig1}a). We define the interferometer output $P_i$ as the fractional zero-momentum population at site $i$, $P_i=N_{i,0}/(N_{i,-2\hbar k}+N_{i,0}+N_{i,+2\hbar k})$.

Because all sites share the same pulse sequence, vibration and laser phase fluctuations contribute a common shot-to-shot phase across the array, while a spatially varying force or field produces relative phase shifts between sites. An endpoint phase difference measures the overall change across the array, while the middle interferometer measures the departure from a line between the endpoints (Fig.~\ref{fig:fig1}b). With $N$ sites, $N-1$ relative phases specify the sampled profile. Additional sites sample the interior and can improve the precision of the fitted shape. Pairwise phase estimates also provide a consistency check. The phase change from site 1 to site 3 should equal the sum of the changes from site 1 to site 2 and from site 2 to site 3. Ellipse fitting estimates each pair phase separately \cite{Foster2002}, and noise in the fringe measurements can introduce bias and scatter in these estimates \cite{RidleyRodgers2024}. The resulting pair phases can therefore disagree with the sum expected from a single spatial profile. Fitting one phase per site makes all differences part of the same spatial profile. The Supplementary Information quantifies the pairwise discrepancies and compares the estimators.

\subsection*{Resolving spatial phase with three interferometers}

\begin{figure}[t]
    \centering
    \includegraphics[width=0.91\linewidth]{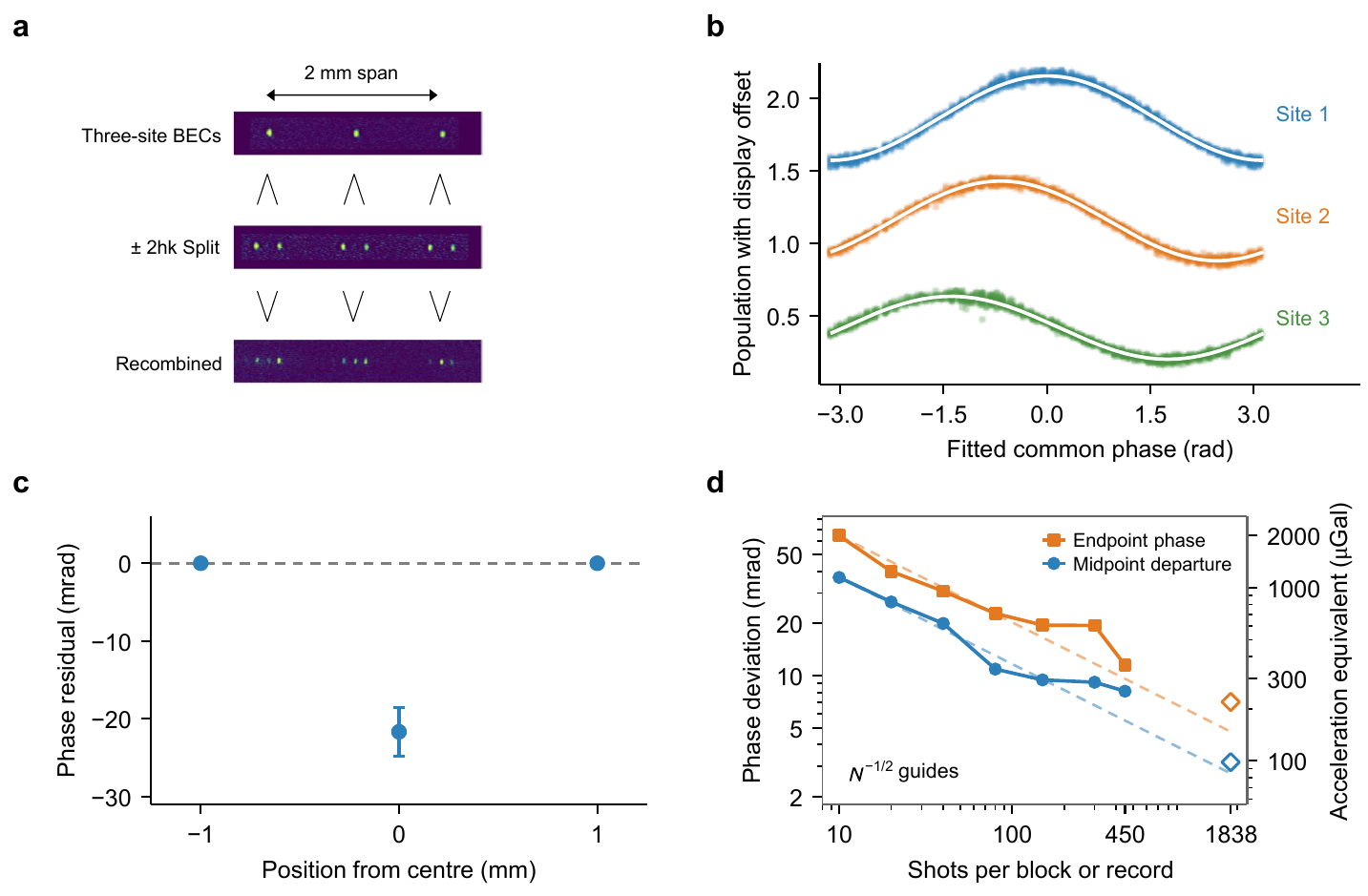}
    \caption{\textbf{Joint phase readout, stability and the midpoint contrast.}
    \textbf{a,} Prepared three-site BECs, separated $\pm2\hbar k$ arms and recombined outputs for a 20~ms interrogation.
    \textbf{b,} Populations from 1838 shots against the jointly inferred common phase. Solid curves show the fitted fringes. The three display offsets are 1.4, 0.7 and 0.
    \textbf{c,} Full-record site phases after subtraction of the line through the two endpoints. The central error bar gives the jackknife standard error.
    \textbf{d,} Adjacent-block deviations of the endpoint phase (orange squares) and midpoint departure (blue circles). Open diamonds are full-record jackknife standard errors. The dashed guides vary as $N^{-1/2}$ and are anchored to the 10-shot points. The right axis converts the same phase deviations to acceleration equivalents for constant axial acceleration at $2T=20$~ms.}
    \label{fig:fig2}
\end{figure}

We first operate three BEC interferometers over a 2.0~mm span with a total interrogation time of 20~ms (Fig.~\ref{fig:fig2}a). Residual vibration and optical path fluctuations sweep the common phase across the fringe during the 1838-shot record. On any one shot, the populations can move substantially even when the relative phases between sites stay fixed. The three simultaneous populations allow us to estimate these relative phases directly. The measured fringes have distinct offsets on a single common phase axis (Fig.~\ref{fig:fig2}b).

We fit all site populations simultaneously to a shared-phase model
\begin{equation}
P_i^{(n)}=P_{0,i}+C_i\cos\!\left(\theta_n+\phi_i\right)+\epsilon_i^{(n)}.
\label{eq:global_model}
\end{equation}
Here $P_{0,i}$ and $C_i$ set the offset and contrast of the fringe, $\theta_n$ is the shared phase on shot $n$, $\phi_i$ is the phase at site $i$, and $\epsilon_i^{(n)}$ is population noise. When the common phase changes, all the populations move along their fringes. The relative shifts between the fringes carry the spatial signal. We estimate these shifts from all sites together. For each shot, the fit gives greater weight to common phases that better match the observed populations \cite{Stockton2007}. This extends differential phase estimation to the array readout. Comparisons with explicit shot-phase fitting and pairwise readout are given in the Supplementary Information.

We describe the profile by its end-to-end phase slope $M=(\phi_3-\phi_1)/L$ and the central phase relative to the endpoint line, $D=\phi_2-(\phi_1+\phi_3)/2$, where $L$ is the endpoint separation and the sites are equally spaced. The long record gives $D=-21.7\pm3.2$~mrad (Fig.~\ref{fig:fig2}c). We calibrate the initial BEC positions independently of the phase fit and use the equal spacing to evaluate this contrast. The standard errors for the midpoint and endpoint phase contrasts are 3.17 and 7.05 mrad, respectively. At $2T=20$~ms, these correspond to constant axial acceleration contrasts of 98 and 219~$\mu$Gal.

Because the sites are read out simultaneously, their phase differences cancel fluctuations shared by all sites on a given shot. Figure~\ref{fig:fig2}d shows how the remaining fluctuations in the endpoint and midpoint contrasts average down. We estimate repeatability by comparing phases from adjacent blocks of up to 450 shots. Separate open symbols mark the jackknife standard errors from the full 1838-shot record. The $N^{-1/2}$ guides show the expected scaling for independent noise and extend to the full record.

\subsection*{A finite magnetic source separates slope and curvature}
\begin{figure}[tbp]
    \centering
    \includegraphics[width=0.91\linewidth]{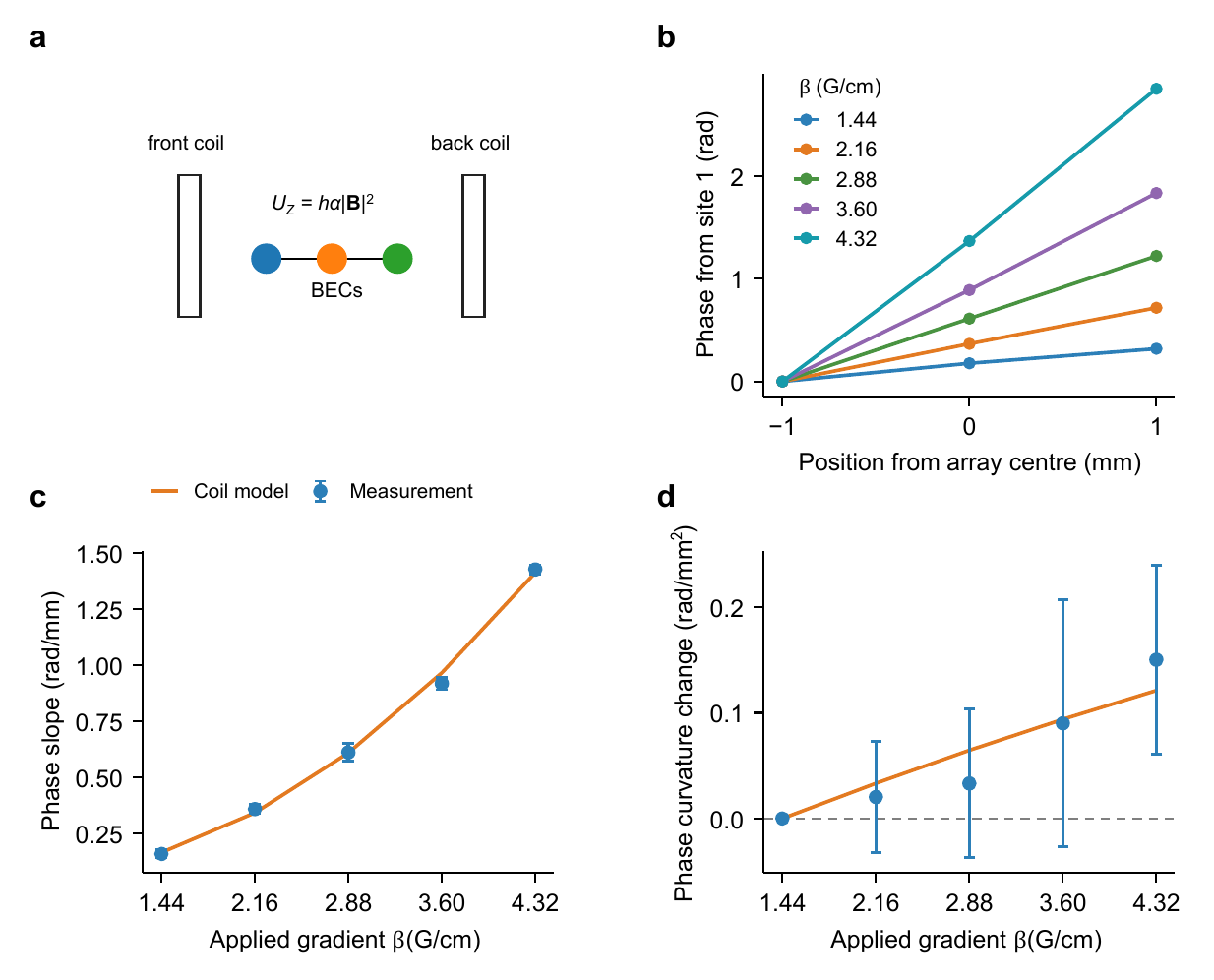}
    \caption{\textbf{Calibrating the slope and testing curvature with a finite magnetic source.}
    \textbf{a,} Three BEC interferometers sample the second-order Zeeman potential generated by a finite front--back pair of rectangular magnetic coils. \textbf{b,} Reconstructed magnetic phases relative to site 1 for increasing applied gradient $\beta$. Points are the three measured site phases and connecting lines show the sampled spatial profile. \textbf{c,} Calibration from the measured phase slope as the source strength is increased. The solid line is the fit to the slope data only. We fit the longitudinal offset $x_c$ using the slope data alone, giving $x_c=-1.23$~mm with the response amplitude fixed. \textbf{d,} Measured change in the phase curvature relative to the $1.44~\mathrm{G\,cm^{-1}}$ setting. The key in panel c applies to both c and d. Orange curves show the finite-coil model and blue points show the measurements. The curvature calculation uses the value of $x_c$ obtained from panel c.}
    \label{fig:fig3}
\end{figure}

We next apply a controlled magnetic source to measure the spatial phase slope and test the curvature of the phase profile. During evaporative cooling, we apply a magnetic field gradient to remove magnetically sensitive components. State-resolved detection identifies the $^{87}$Rb $F=1,m_F=0$ component, for which the leading magnetic response is the quadratic Zeeman shift
\begin{equation}
U_Z(\bm r,t)=h\alpha|\bm B(\bm r,t)|^2,
\label{eq:quadratic_zeeman}
\end{equation}
where $h$ is Planck's constant, $\alpha$ is the quadratic Zeeman coefficient, and $\bm B$ is the local magnetic field. A front--back pair of rectangular coils shapes the magnetic field across the BEC array (Fig.~\ref{fig:fig3}a).

The local form $B(x)=B_0+Gx$ illustrates how the magnetic force varies along the measurement axis. The force is the negative spatial derivative of $U_Z$, which in this limit gives
\begin{equation}
F_x=-2h\alpha B_0G-2h\alpha G^2x.
\label{eq:local_magnetic_force}
\end{equation}
The first term gives the same force at each position. The second gives a force that changes linearly with position and sets the dominant slope of the phase profile. To describe how the profile bends, we calculate the full vector field of the finite coil pair using the Biot--Savart law. At each site, the difference in quadratic Zeeman action along the two interferometer arms gives the predicted magnetic phase (Methods). This calculation links both spatial observables to the same coil geometry and pulse sequence.

As we increase the applied gradient $\beta$, the reconstructed phase profile becomes progressively steeper (Fig.~\ref{fig:fig3}b). For equally spaced sites with spacing $d$, we use the endpoint difference divided by $2d$ for the phase slope. Dividing $\phi_3-2\phi_2+\phi_1$ by $d^2$ gives the curvature estimate. The latter is proportional to the midpoint departure in Fig.~\ref{fig:fig2}c and vanishes for a linear profile. Because these two quantities use different combinations of the same site phases, the slope determines the array position used in the coil calculation, and the curvature tests the predicted interior response.

We determine the effective longitudinal position $x_c$ of the BEC array relative to the coil centre from the measured phase slopes alone. With the response amplitude fixed, the fit gives $x_c=-1.23$~mm (Fig.~\ref{fig:fig3}c). At $4.32~\mathrm{G\,cm^{-1}}$, the phase-slope standard error corresponds to an applied-gradient precision of $0.30~\mu\mathrm{T\,mm^{-1}}$ for this record using the calibrated coil response. The slope calibration fixes $x_c$ for the curvature prediction in Fig.~\ref{fig:fig3}d. Between the weakest and strongest settings, the measured curvature changes by $0.150\pm0.089~\mathrm{rad\,mm^{-2}}$, compared with $0.121~\mathrm{rad\,mm^{-2}}$ from the model. The measured change agrees with the slope-based prediction within the statistical uncertainty. This comparison tests the predicted change in the interior response using a calibration based on the endpoint slope.

\subsection*{Extending spatial sampling to five interferometers}

\begin{figure}[tbp]
    \centering
    \includegraphics[width=0.91\linewidth]{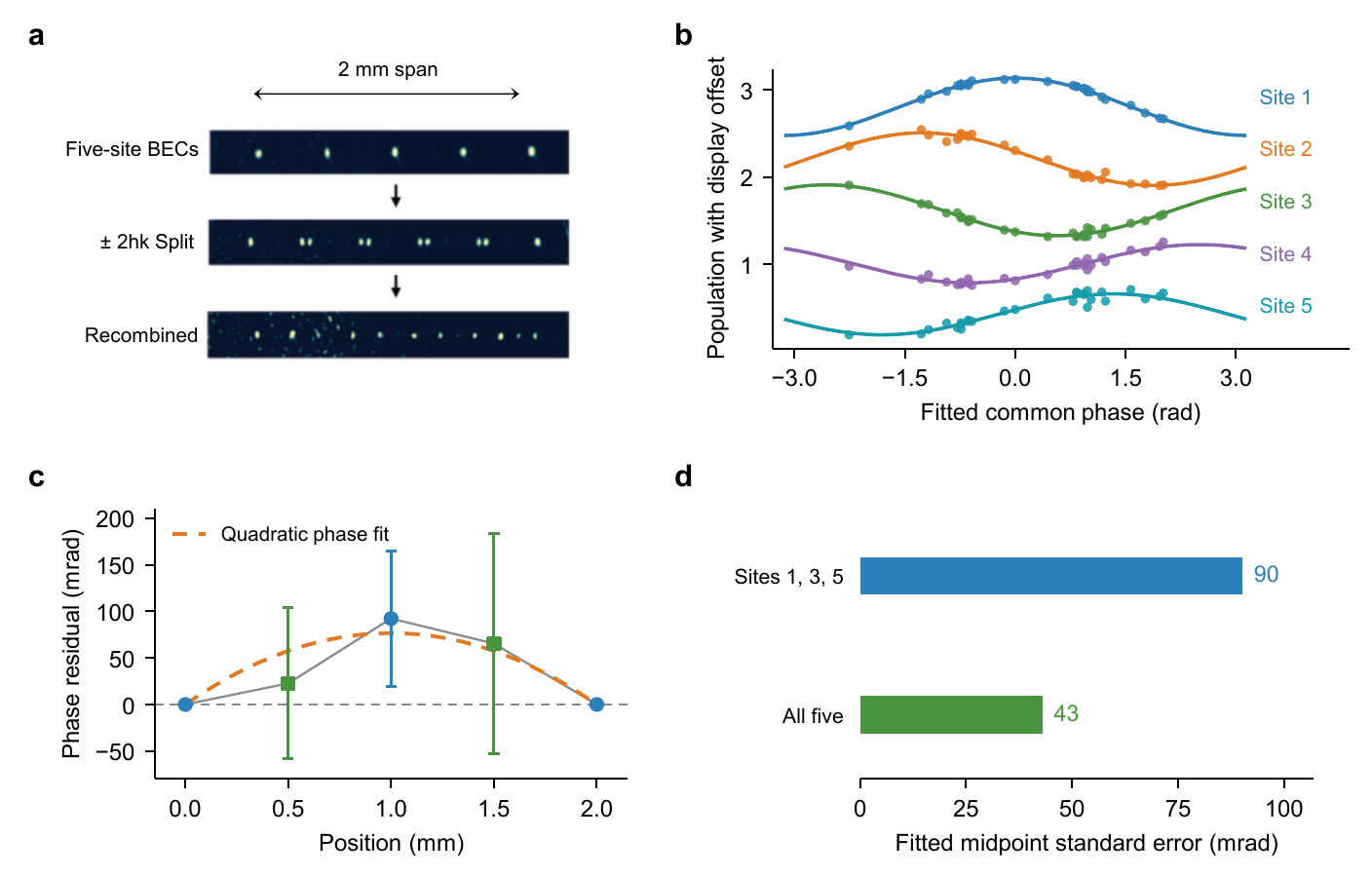}
    \caption{\textbf{Additional sites improve the precision of the curvature fit.}
    \textbf{a,} Prepared BECs, separated arms and recombined outputs across 2.0~mm.
    \textbf{b,} Simultaneous five-site fringes during a 6~ms interrogation. Vertical display offsets are 2.4, 1.8, 1.2, 0.6 and 0.
    \textbf{c,} Reconstructed phase after subtracting the line through sites 1 and 5. The dashed curve shows a quadratic fit to the measured spatial phase. Blue circles mark the centre and endpoints and green squares mark the additional locations. Error bars include the covariance of the endpoint subtraction.
    \textbf{d,} Standard error of the fitted midpoint from paired resamples of the same 28 shots using sites 1, 3 and 5 or all five sites, giving 90 mrad and 43 mrad respectively. Both fits use the same curvature term.}
    \label{fig:fig4}
\end{figure}

We increase the array from three to five BECs over the same 2.0~mm span. The two new sites give us three positions between the endpoints. The reconstruction uses an equally spaced analysis grid with 0.50~mm intervals. We reconstruct the phase from 28 shots at a total interrogation time of 6~ms. The five populations trace simultaneous fringes on a shared phase axis (Fig.~\ref{fig:fig4}a,b).

To isolate what the additional sites contribute, we analyse the same shots first with sites 1, 3 and 5 and then with all five. Both fits estimate the end-to-end phase between sites 1 and 5 over the same 2.0~mm baseline. We fit the same quadratic spatial profile in each case. The two added sites measure the shape on either side of the centre and give the fit two additional constraints. The five-site fit gives a midpoint departure of 77~mrad, corresponding to a fitted phase curvature of $-0.15\pm0.09~\mathrm{rad\,mm^{-2}}$ (Fig.~\ref{fig:fig4}c).

In the 28-shot record at 18.36~$\mathrm{G\,cm^{-1}}$, adding the two interior readouts reduces the resampled standard error of the fitted midpoint from 90 to 43~mrad at fixed baseline and interrogation time (Fig.~\ref{fig:fig4}d). The additional fringes improve estimation of the phase shared by all sites, and their positions constrain the fitted shape on both sides of the centre. The precision gain depends on the operating conditions. We compare all four drive settings and use simulations to examine this dependence in the Supplementary Information.

The three-site magnetic calibration at 20~ms also describes the dominant phase slope measured with five sites at 6~ms using the same response scale (Supplementary Information). This transfers the calibration of the response across the baseline to an array that samples the interior more densely.

\subsection*{Extending spatial phase readout with optical guiding}

\begin{figure}[t]
\centering
\includegraphics[width=0.98\linewidth]{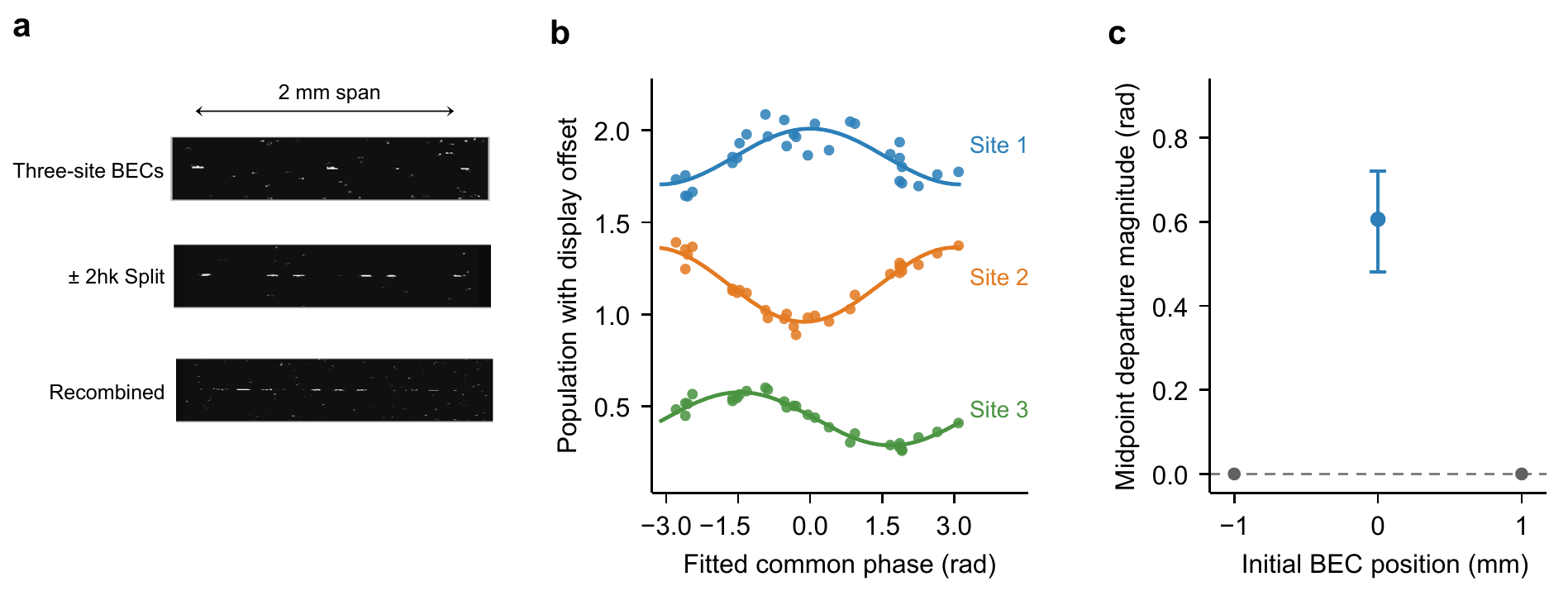}
\caption{\textbf{Guided spatial phase readout after 150 ms.} \textbf{a,} Representative preparation, splitting and recombination images. \textbf{b,} Three populations recovered on each of 30 shots, shown at the fitted common phase with display offsets of 1.44, 0.72 and 0. \textbf{c,} Midpoint departure magnitude of 0.606 rad plotted at the central launch site, with the endpoint line set to zero. The bar shows the local 68\% resampling interval at a 2\% population-noise floor.}
\label{fig:guided}
\end{figure}

In free fall, the available drop distance limits the total interrogation time. In the guided sequence, we prepare the same three-site array and retain transverse confinement in an optical waveguide with a waist of approximately $64~\mu$m. After initial expansion, a 0.5~ms delta kick reduces the spread in atomic velocities and slows further expansion. The guide holds the atoms transversely while the standing-wave pulses split, redirect and recombine the matter waves along the axis. We show that guiding extends the total interrogation time from 20 to 150~ms while preserving identifiable outputs from all three sites (Fig.~\ref{fig:guided}a). Fitting the three outputs from 30 shots then recovers the relative phases across the guided array (Fig.~\ref{fig:guided}b).

The guided three-site reconstruction gives a wrapped midpoint contrast of 0.606~rad (Fig.~\ref{fig:guided}c), with a local 68\% resampling interval of 0.48 to 0.72~rad for the 30-shot record under the population noise model with a 2\% floor. For constant axial acceleration, the calculated scale factor $K_{\rm eff}T^2$ is $(150/20)^2=56.25$ times that of the 20~ms sequence. On this scale, the local statistical interval has an acceleration-equivalent half-width of about 66~$\mu$Gal. The guided array thus retains spatial phase readout within the baseline at a longer interrogation time.

\section*{Discussion}
A force profile can have the same end-to-end change as a smooth background and still bend between the two outer measurement points. We show that the spatial measurements recover information about that bend even when the interferometers undergo large shared phase excursions. By varying the source strength, we separate the magnetic response from phase offsets that remain fixed across the scan. We use the endpoint slope to locate the array in the coil model, and then use the interior contrast to test its prediction for curvature. This is useful when two source distributions give similar gradient signals but differ in how the force varies within the instrument.

The choice of site count and spacing depends on the spatial quantity of interest. The five-site measurement shows how to improve the precision of a curvature fit without lengthening the baseline. For a smooth profile, however, the departure of the middle phase from the endpoint line across three equally spaced sites scales as the square of the site spacing. Shorter spacing therefore makes curvature harder to measure from neighboring triplets at a given phase precision. A fit across the full span can use additional positions and their phase covariance to constrain a smooth profile. At larger site counts, the gain will also depend on the atom number and fringe contrast available at each site and on how well the interrogation phase is shared across the array.

Optical guiding relaxes the free-fall constraint and allows longer interrogation \cite{Krzyzanowska2023,Pandey2026,Moan2020}. We retain spatial phase readout across the three guided sites at 150~ms. The longer sequence also increases the distance over which the arms sample the field. In the guided sequence, the axial arm separation reaches 1.77~mm at the mirror pulse, comparable to the site spacing. The launch positions remain distinguishable in the readout, while the phases reflect the forces integrated along the trajectories. Resolving variations on shorter length scales will require control of those trajectories, the widths of the expanding clouds and the position dependence of the guide potential. Spatial variations in optical confinement can produce position-dependent phase shifts \cite{panda2024,panda2024measuring}. Matched reference measurements could characterize and subtract stable guide forces, helping distinguish weak external forces as interrogation time increases.

These considerations give separate roles to denser sampling and longer interrogation. More sites constrain the shape of the spatial profile. Longer interrogation increases the phase response to weak forces, as does increasing the momentum separation \cite{rodzinka2024optimal}. As a projection, retaining the 20~ms midpoint phase standard error of 3.17~mrad at 150~ms would give a constant-acceleration equivalent of about 1.7~$\mu$Gal. Quantum enhancement could further improve precision in selected spatial combinations \cite{malia2022,greve2022}. Adding interior sites constrains how a force varies across the array, and optical confinement gives weak forces longer to accumulate a measurable phase. Together, these capabilities offer a route to resolving weaker spatial variations within a fixed span.

\section*{Methods}

\paragraph{BEC preparation and array generation.}
The experiment begins with laser cooling and evaporative cooling of $^{87}$Rb atoms to Bose--Einstein condensation in optical dipole traps. Multiple BECs are produced along the measurement axis using a multi-frequency acousto-optic modulator waveform, which controls the number and positions of the trapping sites. The three-site measurements use a 2.0~mm total span with 1.0~mm nearest neighbour spacing. The five-site measurements use the same 2.0~mm span with 0.5~mm spacing. We calibrate the initial BEC positions independently of the phase reconstruction and use the equal spacing in the fits. Typical atom numbers in free fall are $10^4$ per site for the three-site array and $6\times10^3$ per site for the five-site array. The guided array contains of order $10^3$ atoms per site. The BECs provide localized samples and narrow momentum distributions for diffraction. The fit uses the coherence of each interferometer and does not require coherence between sites. The Supplementary Information gives the expansion and interaction scales.

\paragraph{Standing-wave atom interferometer.}
The BEC array is prepared in a 1064 nm optical dipole trap. The free-fall measurements release the atoms before the first pulse. For guided operation, we prepare the three BECs in individual traps and use a common optical waveguide to confine all three sites transversely during interrogation. After initial expansion, we apply a $0.5$~ms delta kick to reduce the axial velocity spread. The Supplementary Information gives the expansion estimates. All sites are interrogated simultaneously by the same symmetric three-pulse standing-wave sequence. The standing-wave diffraction pulses use light near the $^{87}$Rb D$_2$ wavelength, $\lambda\simeq780$~nm, with $k=2\pi/\lambda$ \cite{steck2001rubidium}. At $t=0$, a diffraction pulse couples atoms initially near zero momentum into the counterpropagating states $+2\hbar k$ and $-2\hbar k$. After a free-evolution time $T$, a mirror pulse reverses the relative motion. A final diffraction pulse at $2T$ recombines the two arms. The pulse timing defines the acceleration response function \cite{Cheinet2008}. The arm-to-arm momentum separation is $4\hbar k$, corresponding to an effective interferometer wave vector $K_{\rm eff}=4k\simeq3.22\times10^7~\mathrm{m^{-1}}$. We use pulse separations of $T=10$~ms for three sites in free fall, $T=3$~ms for five sites in free fall, and $T=75$~ms for three guided sites. The corresponding total interrogation times $2T$ are 20, 6 and 150~ms.

The interferometer phase is the difference in action accumulated along the two matter-wave trajectories. The finite magnetic source calculation evaluates this action along trajectories calculated from the launch geometry and pulse sequence. For a slowly varying acceleration $a$ along the interferometer axis, the familiar approximation is $\phi\simeq K_{\rm eff}aT^2$. A spatially varying acceleration then gives a spatially varying phase. The same principle applies to other forces and potentials. Any interaction that changes the differential action of the two arms can produce a site-dependent phase. Each horizontal site coordinate in the figures labels one interferometer launch position. The measured phase samples the force along the matter-wave trajectories. The free-fall trajectories include vertical motion, while the waveguide confines the atoms transversely during the guided sequence.

\paragraph{Site-resolved detection.}
After the final diffraction pulse, the atoms expand during time of flight and the $-2\hbar k$, $0$ and $+2\hbar k$ momentum classes separate spatially. We determine the populations in the three output classes independently for every BEC using site-specific regions of interest. Background-subtracted populations are normalized to the total detected population of each site. The normalized zero-momentum fraction is the interferometer output $P_i$ used in the phase reconstruction.

\paragraph{Joint reconstruction of the spatial phases.}
Equation~\ref{eq:global_model} describes all site outputs with one common phase $\theta_n$ for each shot and one phase offset $\phi_i$ for each site. The common phase fluctuates freely from shot to shot. The site phases, contrasts and population offsets are fitted over the full record. Writing
\begin{equation}
C_i\cos(\theta_n+\phi_i)=A_i\cos\theta_n+B_i\sin\theta_n,
\qquad A_i=C_i\cos\phi_i,\quad B_i=-C_i\sin\phi_i,
\end{equation}
puts the simultaneous population vector in the form
\begin{equation}
\bm P^{(n)}=\bm P_0+\bm A\cos\theta_n+\bm B\sin\theta_n+\bm\epsilon^{(n)}.
\label{eq:affine_plane_methods}
\end{equation}
The vectors $\bm A$ and $\bm B$ define the plane traced by the populations as the shared phase varies. We use the first two principal components of the centred populations to initialize the shot phases. The least-squares fit minimizes the sum of squared population residuals across sites and shots. The likelihood fit averages over a uniform distribution of possible common phases on each shot and estimates the site phases and fringe parameters jointly. At a given common phase, we model the population noise as Gaussian and fit a separate standard deviation for each site. We impose a lower bound on each fitted population-noise standard deviation. For the 1838-shot record, we use a 2\% population-noise floor for the fringe display and adjacent-block analysis, and a 1\% floor for the full-record phase estimates and their jackknife standard errors. The Supplementary Information gives the likelihood and compares it with shot-phase least squares and independent pair fits.

Spatial sensing uses phase differences across the array. Adding the same constant to every $\phi_i$ can be absorbed by an equal and opposite shift of every $\theta_n$, leaving the predicted populations unchanged. We set $\phi_1=0$ and report all other site phases relative to site 1. The fitted quantities used for spatial sensing are differences such as $\phi_2-\phi_1$ and $\phi_3-\phi_1$. The joint solution is defined modulo $2\pi$ and has an overall phase orientation symmetry. For the free-fall scans, we report the branch continued across neighboring sites and source settings. The branch is initialized from the observed phase steps independently of the coil model. The guided midpoint magnitude is $D_{\rm w}=|\wrap(\phi_1-2\phi_2+\phi_3)|/2$, where wrapping maps the phase to $(-\pi,\pi]$. This contrast is invariant under reflection of the fitted phases and addition of integer multiples of $2\pi$.

\paragraph{Covariance of the spatial phase.}
The fitted relative phases are correlated because they share the same shot populations and the same phase reference. We resample whole shot vectors and repeat the fits to obtain the covariance of the site phases. For a linear phase contrast with weights $\bm w$, the variance is $\bm w^{\mathsf T}\Sigma_\phi\bm w$. We check the separate pair fits by comparing a direct phase difference with the sum of phase differences through an intermediate site \cite{Jiang2011HodgeRank}. The two paths give the same difference for a single phase profile. This equality follows directly for differences taken from the joint site phases. To assess the fringe model independently, we use withheld populations.

\paragraph{Spatial phase coordinates.}
The endpoint phase difference and the midpoint departure are linear contrasts of the fitted phases. Five-site profiles are reconstructed from the fitted site phases before any spatial model is applied. For the matched-channel comparison, both fits use the same endpoints and midpoint to define the contrasts. We fit the same spatial model, a line plus a curvature term, to each channel subset.

\paragraph{Magnetic source and atomic state.}
A controlled spatially varying force is produced by a finite pair of rectangular magnetic coils on opposite sides of the BEC array. The current settings for the three-site and five-site scans are given in the Supplementary Information. A magnetic field gradient during evaporation removes atoms in magnetically sensitive states. In the state-resolved detection used for this measurement, only the $F=1,m_F=0$ component is observed above the detection threshold. For this state, equation~\eqref{eq:quadratic_zeeman} gives the leading magnetic energy shift with $\alpha=-287.575~\mathrm{Hz\,G^{-2}}$ from the low-field expansion of the Breit--Rabi formula \cite{steck2001rubidium}. We use the coil geometry to calculate $\bm B(\bm r,t)$ along the atomic trajectories, including its departures from the local linear field used in equation~\eqref{eq:local_magnetic_force}.

\paragraph{Finite-source interferometer phase and calibration.}
The magnetic contribution to the interferometer phase at site $i$ is calculated from the difference in quadratic Zeeman action accumulated along the two interferometer trajectories,
\begin{equation}
\delta\phi_i^{B}
=
-2\pi\alpha
\int_0^{2T}
\left[
|\bm B(\bm r_{i,+}(t),t)|^2
-
|\bm B(\bm r_{i,-}(t),t)|^2
\right]dt .
\end{equation}
The trajectories $\bm r_{i,\pm}(t)$ are calculated from the initial BEC positions, the $\pm2\hbar k$ momentum states and the free-fall motion during the pulse sequence. 

The finite-source response depends on the effective longitudinal position $x_c$ of the BEC array relative to the coil centre. The response amplitude is fixed by the magnetic calibration. We determine $x_c$ only from the three-site slope data by minimizing the slope residuals. The curvature data are excluded from this determination and are compared with the calculated response. Coil dimensions, current settings and additional calibration details are given in the Supplementary Information.

\paragraph{Statistical analysis.}
We use resampling to estimate the statistical standard error of each fitted phase unless we report an interval. Figure~\ref{fig:fig2}d shows deviations between adjacent blocks alongside the full-record standard errors. For the full-record phase estimates, we use a 20-block delete-block jackknife \cite{Quenouille1956,Tukey1958,Kunsch1989}. We resample complete experimental shots to preserve correlations among simultaneously measured sites \cite{Efron1992}. The phase extraction is repeated for each resampled data set. For quantities formed from several pairwise baselines, the same whole-shot resample is used for every baseline, preserving correlations among the estimates. We use the covariance of the resampled phases to calculate uncertainties in the slope, curvature and endpoint-subtracted profiles.

\section*{Data availability}
Source data are provided with this paper.

\section*{Funding}
Research presented in this manuscript was supported by the Los Alamos National Laboratory (LANL) Laboratory Directed Research and Development (LDRD) programme under project numbers 20230333ER, 20240189ER, and 20258036CT-ENG. Los Alamos National Laboratory is managed by Triad National Security, LLC, for the National Nuclear Security Administration of the U.S. Department of Energy under Contract No. 89233218CNA000001. This paper is approved for public release under LA-UR-26-28045.

\section*{Author contributions}
\begingroup\setlength{\emergencystretch}{1em}
C.R. conceptualized the experimental protocols. V.C. led the project, performed the experiments, analyzed the data, and drafted the manuscript. A.M. contributed to preliminary data collection and analysis. G.D.M. contributed to analysis methods and gravity gradient noise applications. K.C.H. contributed to the design and construction of the apparatus and preliminary gradiometer measurements. All authors reviewed the manuscript.
\par\endgroup

\section*{Competing interests}
Patent protection is being sought for aspects of the work described in this manuscript.

\renewcommand{\bibfont}{\small}
\bibliographystyle{naturemagdoi}
\makeatletter
\providecommand{\Doi}[2]{\href{https://doi.org/#1}{\@gobble#2}}
\makeatother
\bibliography{refs}

\end{document}